\documentclass[10pt,letterpaper]{article}

\usepackage[margin=0.96in,footskip=0.4in]{geometry}
\usepackage[T1]{fontenc}
\usepackage[utf8]{inputenc}
\usepackage{amsmath,amssymb,amsfonts}
\usepackage{graphicx}
\usepackage{booktabs}
\usepackage{tabularx}
\usepackage{makecell}
\usepackage{xcolor}
\usepackage[font=small,labelfont=bf,labelsep=space]{caption}
\usepackage[numbers,sort&compress]{natbib}
\usepackage{authblk}
\usepackage[title]{appendix}
\usepackage[colorlinks=true,allcolors=blue]{hyperref}
\usepackage{docmute}                

\renewcommand{\figurename}{Fig.}   

\newcounter{suppnote}

\newcommand{\tocitem}[1]{\addcontentsline{toc}{section}{#1}}

\makeatletter
\renewcommand{\title}[2][]{\gdef\@title{#2}}          
\newcommand{\fnm}[1]{#1}
\newcommand{\sur}[1]{#1}
\newcommand{\orgdiv}[1]{#1}
\newcommand{\orgname}[1]{#1}
\newcommand{\orgaddress}[1]{#1}

\newcommand{\city}[1]{#1}
\newcommand{\postcode}[1]{#1}
\newcommand{\state}[1]{#1}
\newcommand{\country}[1]{#1}
\newcommand{\nomail}{}
\newcommand{\@corremail}{}
\newcommand{\email}[1]{\gdef\@corremail{#1}}
\let\AB@authorplain\author                             
\renewcommand{\author}{\@ifstar{\AB@corrauthor}{\AB@authorplain}}
\newcommand{\AB@corrauthor}[2][]{\AB@authorplain[#1,*]{#2}}

\newcommand{\@snabstract}{}
\newcommand{\@snkeywords}{}
\renewcommand{\abstract}[1]{\gdef\@snabstract{#1}}
\newcommand{\keywords}[1]{\gdef\@snkeywords{#1}}
\date{}
\let\@origmaketitle\maketitle
\renewcommand{\maketitle}{%
  \@origmaketitle
  \ifx\@corremail\@empty\else
    \begin{center}\small\textsuperscript{*}Corresponding author: \href{mailto:\@corremail}{\@corremail}\end{center}
  \fi
  \begin{origabstractenv}\@snabstract\end{origabstractenv}
  \ifx\@snkeywords\@empty\else
    \par\noindent{\small\textbf{Keywords:} \@snkeywords}\par
  \fi
  \bigskip}
\newcommand{\backmatter}{}
\newcommand{\bmhead}[1]{\paragraph*{#1}}
\let\origfigure\figure
\renewcommand{\figure}[1][]{\origfigure[!htbp]}       
\let\origtable\table
\renewcommand{\table}[1][]{\origtable[!htbp]}
\makeatother

\begin{document}

\addtocontents{toc}{\protect\setcounter{tocdepth}{-10}}


\title[Origin of diverse scaling laws]{A simple origin for diverse scaling laws in neural activity}

\author[1]{\fnm{Benyuan} \sur{Liu}}\nomail
\author[1,2]{\fnm{Eslam} \sur{Abdelaleem}}\nomail
\author*[1,2]{\fnm{Audrey} \sur{Sederberg}}\email{audrey.sederberg@gatech.edu}

\affil[1]{\orgdiv{School of Physics}, \orgname{Georgia Institute of Technology}, \orgaddress{\city{Atlanta}, \postcode{30332}, \state{GA}, \country{USA}}}
\affil[2]{\orgdiv{School of Psychological and Brain Sciences}, \orgname{Georgia Institute of Technology}, \orgaddress{\city{Atlanta}, \postcode{30332}, \state{GA}, \country{USA}}}

\abstract{Scale-free patterns across neural populations are observed throughout the brain, with a zoology of scaling exponents reported across brain regions, species, and experimental conditions. Why these differences arise is not known. Scaling has been reproduced by networks tuned to criticality and by models in which neurons are coupled to a few latent inputs. We ask how each accounts for differences in exponents and explains empirical observations better. In a locally interacting network tuned to criticality, we show that measured exponents depend on network size and on whether neurons are sampled locally or randomly, even within a field of view much smaller than the network. In large recordings from mouse visual cortex and hippocampus, we show that local and random sampling gave nearly the same exponents, consistent with shared inputs rather than local interactions. In the latent-variable model, the parameters that produce scaling also produce realistic firing-rate heterogeneity. With these parameters, the model reproduces most reported exponents, whereas the critical network does not. The latent-variable model also accounts for differences between brain regions, behavioral states and clinical groups, and predicts greater firing-rate heterogeneity in cortex than thalamus, consistent with independently analyzed recordings. Surprisingly, a not-so-realistic model, but with the ``correct'' ingredients of low dimensionality and heterogeneous firing rates, explains the empirical observations better and helps predict and interpret changes among them.}

\keywords{phenomenological renormalization group (pRG), scaling, neural variability, criticality, finite-size effects}

\maketitle

\section{Introduction}
Recordings of thousands to a million neurons at once~\cite{stringerHighdimensionalGeometryPopulation2019,manleySimultaneousCortexwideDynamics2024} now show how activity changes across different brain regions and how it relates to behavior~\cite{stringer2019spontaneous,steinmetz2019distributed}, yet each recording covers a small fraction of neurons in the brain. Learning about the entire population from a recorded subset is possible when neural statistics follow scaling laws. In statistical physics, a system shows \emph{scaling} when the statistics of a group of units change with group size as a power law. Measurements on small groups then predict the statistics of larger groups, as far as the power law extends. The renormalization group (RG) explains such scaling in systems of identical units that interact with their neighbors~\cite{wilson1971renormalization,kadanoff1966scaling}. Neurons differ widely in their firing rates~\cite{buzsaki_log-dynamic_2014} and often interact with distant neurons~\cite{ohMesoscaleConnectomeMouse2014}. Despite these differences from idealized physical models, an RG analysis adapted to neural systems showed multiple kinds of scaling in large populations in the mouse hippocampus~\cite{meshulam2019} and beyond~\cite{morales2023}, suggesting broader relevance across neural systems. 

Observed scaling exponents differ between brain regions, behavioral states and clinical groups~\cite{meshulam2019, ponce2023critical,morales2023, munn2024,castro2025,cambrainha_hierarchical_2026}. In some comparisons the exponents agree, for example between calcium imaging~\cite{meshulam2019} and electrophysiology in the mouse hippocampus~\cite{morales2023}, and for the scaling of variance across the five species~\cite{munn2024}. Across brain regions, the exponents differ by more than their reported uncertainty~\cite{morales2023}. They also differ measurably between behavioral states~\cite{cambrainha2024criticality} and between patients with early psychosis and healthy controls~\cite{topal2026psychosis}. What these differences mean for the organization of neural populations raises the question of what sets the exponents in the first place. 

Two categories of models have been used to account for scaling observations in neural populations. The first category of models invokes dynamics tuned to criticality~\cite{morales2023, nicoletti2020}. Models of critical neural dynamics, including randomly connected networks~\cite{morales2023} and a two-dimensional contact process at criticality~\cite{nicoletti2020}, produce scaling under the RG analysis. Exponents in such models depend on finite-size effects and proximity to criticality~\cite{nicoletti2020}. In the second category, neurons are modeled as independent units, inheriting correlations through shared coupling to a relatively small number of hidden inputs that change in time~\cite{morrell2021}. Such models reproduce scaling~\cite{morrell2021,briguglioPlacecellHeterogeneityUnderlies2026} and other signatures of criticality~\cite{Schwab2014,morrellNeuralCriticalityEffective2024}. Exponents depend on model parameters, but finding parameters yielding scaling may pose a fine-tuning problem~\cite{morales2023, meshulamStatisticalMechanicsNetworks2024}. While past work established that scaling is possible, existing models do not explain the range of exponents reported experimentally. 

Here, we contrast these two accounts of scaling, comparing theoretical predictions to exponents reported in neural data, including calcium imaging, electrophysiology, and fMRI datasets. We first establish finite-size and sampling effects in both models, as well as tuning requirements for scaling in the LV model. Surprisingly, we find that the requirements for scaling in the LV model are met when the firing rate distribution minimally matches the coefficient of variation of empirical firing rate distributions. Within the parameter regime generating scaling, the LV model reproduces the range of exponent values and relationships reported across experimental systems. We use the model to account for shifts in exponents between brain regions, behavioral states, and clinical groups, and test the models' contrasting predictions for spatial sampling directly in a new analysis of recently available neural recordings~\cite{pachitariu2026critical}. Our results rule out a class of critical models with local interactions and offer a statistical framework for interpretation of large-scale neural population activity more broadly.

\section{Results}
\subsection{Scaling exponents differ across recordings and two classes of models}

Building on the standard RG approach, the phenomenological renormalization group (pRG) is adapted to systems in which interactions are not known~\cite{meshulam2019}. In pRG analysis, correlation is used as a proxy for interaction, and neurons whose activity is most correlated are merged (Fig.~\ref{fig:prg}A). The merging is repeated iteratively, yielding clusters of size $K = 2^k$  on the $k^{\textrm{th}}$ iteration. Several statistics scale with cluster size: the variance of cluster activity ($\sigma^2 \sim K^{\alpha}$, Fig.~\ref{fig:prg}B), the probability that all neurons in a cluster are silent ($-\ln P_{\textrm{silence}} \sim K^{\beta}$, Fig.~\ref{fig:prg}C) and the eigenvalue spectrum of the covariance within a cluster ($\textrm{eigenvalue}(r) \sim (r/K)^{-\mu}$, Fig.~\ref{fig:prg}D). Independent neurons give trivial values of the three exponents ($\alpha = 1$, $\beta = 1$, $\mu = 0$), and departures from these values reflect correlations among neurons.  

\begin{figure}[p]
\centering
\includegraphics[width=\linewidth,height=\textheight,keepaspectratio]{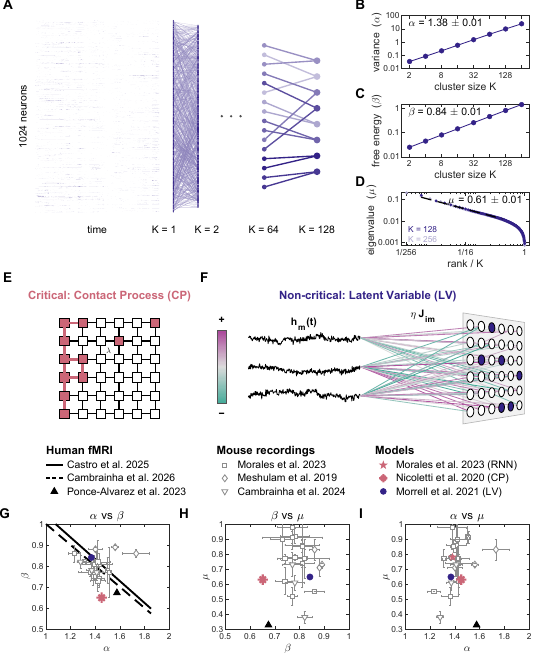}
\end{figure}
\begin{figure}[!t]
\caption{\textit{(Previous page.)} \textbf{Two classes of models that could explain spatial scaling in high-dimensional neural recordings.}
(\textit{A})~pRG procedure, illustrated for data simulated from the LV model. Left: activity of the 1024 analyzed neurons over time. Right: at each step, the most correlated pairs of units are merged (by correlation), giving clusters of size $K = 1, 2, \ldots, 64, 128$.
(\textit{B--D})~pRG scalings. (\textit{B})~Variance of cluster activity versus cluster size $K$; the slope is $\alpha$. (\textit{C})~Free energy of silence versus $K$; the slope is $\beta$. (\textit{D})~Eigenvalues of the cluster covariance matrix versus rank$/K$ for clusters of size $K = 128$ (dark blue) and $K = 256$ (light blue); dashed line, power-law fit for $K = 128$, with slope $\mu$. Exponents are mean $\pm$ s.d.\ over three independent simulations.
(\textit{E})~Critical model: two-dimensional contact process (CP) at the critical spreading rate $\lambda_c$. Each active site (pink) becomes inactive at rate 1 and activates each inactive nearest neighbor at rate $\lambda/4$. At $\lambda_c$, clusters of active sites span the lattice (schematic).
(\textit{F})~Non-critical model: Latent Variable (LV) model. Binary neurons $s_i \in \{0, 1\}$ with bias $\varepsilon$ are coupled with strength $\eta J_{im}$ to a small number of shared latent variables $h_m(t)$. The couplings $J_{im}$ are random (magenta, positive; teal, negative; grey, near zero) and carry no spatial structure. Filled circles, active neurons.
(\textit{G--I})~Pairwise exponent relationships reported previously. Black, human fMRI: Castro et al.~\citep{castro2025} (solid line, regression), Cambrainha et al.~\cite{cambrainha_hierarchical_2026} (dashed line, $\beta = (3-\alpha)/2$), and Ponce-Alvarez et al.~\cite{ponce2023critical} (triangle). Grey open symbols, mouse recordings: brain areas from extracellular electrophysiology (squares; data,~\cite{steinmetz2019distributed}; analysis,~\cite{morales2023}; 14 of 16 areas, see Supplementary Table~\ref{SI-tab:morales}), hippocampal calcium imaging (diamonds; data,~\cite{gauthierDedicatedPopulationReward2018}; analysis,~\cite{meshulam2019}), and mouse visual cortex during an active task, passive replay and non-natural stimuli (inverted triangles,~\cite{cambrainha2024criticality}). Error bars as reported. Pink, critical models: critically tuned recurrent neural network (star,~\cite{morales2023}) and two-dimensional contact process (asterisk,~\cite{nicoletti2020}). Blue, the non-critical LV model (circle,~\cite{morrell2021}). Not all studies reported all three exponents. (\textit{G})~$\beta$ versus $\alpha$. (\textit{H})~$\mu$ versus $\beta$. (\textit{I})~$\mu$ versus $\alpha$.}
\label{fig:prg}
\end{figure}

An example of a critical model yielding pRG scaling is the two-dimensional contact process (CP). In the CP, active sites on a lattice activate their nearest neighbors, and at the critical rate $\lambda_c$ clusters of active sites span the lattice (Fig.~\ref{fig:prg}E). At its critical point, the CP shows power laws in variance, free energy, and eigenvalue spectra under pRG~\cite{nicoletti2020}. A random recurrent network (RNN) tuned near criticality also shows scaling of variance and of the eigenvalue spectrum, but not of free energy, as the model has no silent state~\cite{morales2023}. We therefore focus on the CP model, allowing analysis of $\alpha$, $\beta$, and $\mu$.

In a latent variable (LV) model that can produce pRG scaling~\cite{morrell2021}, neurons are coupled to several latent variables (Fig.~\ref{fig:prg}F). The coupling between neurons and latent variables is random and distributed, such that any neuron may couple to any latent variable, without order (Methods). The model has three parameters: the number of latent variables $N_f$, the coupling strength $\eta$, and the bias $\varepsilon$, which sets the sparsity of activity. 

To compare theoretical predictions of exponents to observations, we collected the exponents reported in experimental studies that measured at least two of the three exponents (Fig.~\ref{fig:prg}G--I): three of human fMRI~\cite{castro2025,cambrainha_hierarchical_2026,ponce2023critical} and three of mouse recordings, from calcium imaging in the hippocampus~\cite{meshulam2019}, and extracellular electrophysiology across brain areas~\cite{morales2023} and visual cortex in different behavioral states~\cite{cambrainha2024criticality}. Across the mouse recordings, $\alpha$ ranged from about $1.2$ to $1.7$, $\beta$ from $0.73$ to $0.89$ and $\mu$ from about $0.4$ to $1.0$ (Fig.~\ref{fig:prg}G--I). The exponents were not independent of each other: most mouse recordings fell close to the relationship $\beta = (3-\alpha)/2$ reported for human fMRI~\cite{cambrainha_hierarchical_2026}, with the hippocampal calcium imaging data lying above it (Fig.~\ref{fig:prg}G). By contrast, $\mu$ varied widely (Fig.~\ref{fig:prg}H,I). Exponents from a version of the LV model including both place fields and latent variables~\cite{morrell2021} (Fig.~\ref{fig:prg}G--I) and from the critical RNN (Fig.~\ref{fig:prg}I) lie close to certain experiments, but do not account for the range observed experimentally, while exponents from the CP simulated on a finite lattice~\cite{nicoletti2020} differed from experimental values. However, the CP was simulated at a single lattice size. We next examine whether and size-dependent effects could explain the CP's mismatch with experimental values.

\subsection{Exponents of the critical model depend on sampling geometry}
\label{subsec:subsampling}
Scaling exponents in a finite, critically tuned system depend on the size of the system. In an experiment, where a fixed number of neurons was recorded, the relevant system size would be set by either the effective size of the brain area recorded or, in the case of fMRI, the entire brain. It is possible that the variation in exponents observed in Fig.~\ref{fig:prg}G--I arises from differences in network extent across different recordings. Additionally, connectivity between neurons is partly determined by physical location, so how neurons are sampled in space will affect the interactions within a sampled population. We therefore examined how these factors change exponents in both models.

\begin{figure}[p]
\centering
\includegraphics[width=\linewidth,height=\textheight,keepaspectratio]{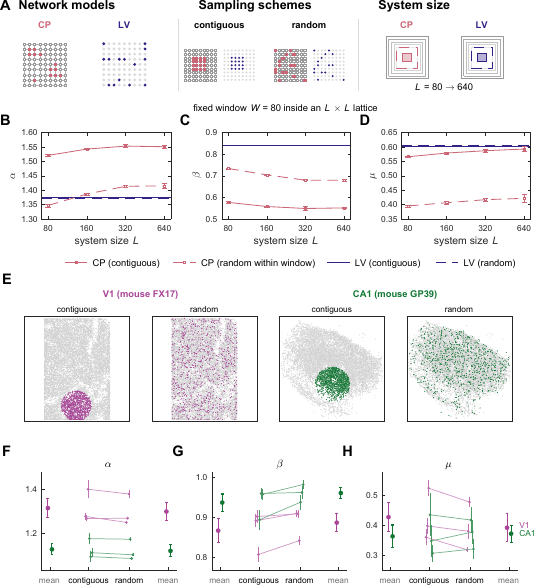}
\end{figure}
\begin{figure}[!t]
\caption{\textit{(Previous page.)} 
\textbf{Sampling and size effects in models and data.}
(\textit{A})~Schematics (not to scale). Left: network models. LV neurons are unconnected units, and their positions are only an arrangement; CP sites are joined to their nearest neighbors on a lattice. Middle: sampling schemes. The 1024 analyzed units are either a contiguous $32 \times 32$ field of view or drawn at random. Right: system size. A fixed $32 \times 32$ field of view (shaded) and a fixed $W \times W$ field of view around it (dashed) are taken from networks of $N = L^2$ units, $L = 80 \rightarrow 640$.
(\textit{B--D})~$\alpha$, $\beta$ and $\mu$ of the contact process at $\lambda_c$ (CP; pink) when the random draws are restricted to a fixed $W \times W$ field of view ($W = 80$, i.e.\ $W/b = 2.5$, where $b = 32$ is the side of the contiguous field of view) inside an $L \times L$ lattice, $L = 80, 160, 320, 640$. Solid lines, filled markers: contiguous $32 \times 32$ field of view at the center of the field of view; dashed lines, open markers: 1024 sites drawn at random within the field of view. At $L = 80$ the field of view is the whole lattice. Mean $\pm$ s.d.\ over three independent simulations, each averaged over two field of view positions. Blue, latent variable (LV) model ($N_f = 10$, $\eta = 3$, $\varepsilon = 8$) with contiguous (solid) and random (dashed) sampling, averaged over system sizes; its exponents do not depend on $L$ or on how units are sampled.
(\textit{E})~Sampling of 1024 neurons in two-photon calcium imaging recordings from mouse primary visual cortex (V1, magenta; example mouse FX17~\cite{pachitariu2026critical}) and hippocampus (CA1, green; example mouse GP39~\cite{pachitariu2026critical}). Grey, all recorded neurons. Contiguous: the 1024 neurons nearest to one of 10 centers on a $5 \times 2$ grid (one center shown). Random: one of 10 random draws of 1024 neurons.
(\textit{F--H})~$\alpha$, $\beta$ and $\mu$ of V1 (magenta) and CA1 (green) for contiguous and random sampling. Each line is one recording session, mean $\pm$ s.d.\ over its 10 contiguous field of views or 10 random draws. Large symbols at the sides: mean over sessions $\pm$ s.e.m.\ for contiguous (left) and random (right) sampling.}
\label{fig:sampling}
\end{figure}

In an experiment, neurons can only be drawn from the field of view, which may be a small part of a much larger network. For the following analyses, we assumed that $1024$ neurons had been recorded from either the LV or the CP model (Fig.~\ref{fig:sampling}A). Neurons were selected either at random or as a contiguous block of size $b\times b = 32^2 = 1024$ in a field of view. We fixed the field of view to have size $W\times W = 80^2 = 6400$ and embedded it in networks of increasing size, from $L\times L = 6400$ to $L\times L = 640^2  = 409600$. Random samples are drawn only from within the field of view (Fig.~\ref{fig:sampling}B--D). Across all network sizes, we observed a gap between contiguous and random sampling ($0.13$ and $0.17$ for each of the three exponents), much larger than the variation across resampling draws($0.01$, Fig.~\ref{fig:sampling}B--D). The exponents no longer changed between $L = 320$ and $L = 640$ (Fig.~\ref{fig:sampling}B--D). At criticality, correlations decay as a power of distance at every scale, so the sampling effect of drawing contiguous or random sets of cells is set by the ratio $W/b$ of field of view to block size rather than by the size of the system. A critical system with local interactions thus shows a large sampling effect even when observed through a field of view much smaller than the system.

\subsection{Scaling exponents in visual cortex and hippocampus depend only weakly on sampling}
We then asked whether the exponents measured in neural data show the same sensitivity to sampling geometry. In two-photon calcium imaging recordings from mouse V1 and hippocampal CA1~\cite{pachitariu2026critical}, we selected 1024 neurons either as a spatially contiguous group (the neurons nearest to one of 10 centers tiling the field of view) or at random from all recorded neurons (Fig.~\ref{fig:sampling}H), mirroring the two sampling schemes used in the models. Each field of view contained a few thousand neurons (mean, $5790$ neurons, $n= 16$ recordings; range, $1588$ to $9247$), corresponding to $W/b \approx 2$--$3$, where b is the size of subsampling. 

Random sampling changed the exponents by at most $0.04$ in either area, less than the uncertainty of each exponent and several times smaller than the shifts of $0.13$--$0.17$ produced by comparable resampling in the CP. In V1, $\alpha$ went from $1.31 \pm 0.04$ to $1.30 \pm 0.04$, $\beta$ from $0.87 \pm 0.03$ to $0.89 \pm 0.02$, and $\mu$ from $0.43 \pm 0.05$ to $0.39 \pm 0.05$ (three sessions; Fig.~\ref{fig:sampling}I--K, magenta). In CA1, $\beta$ went from $0.94 \pm 0.02$ to $0.96 \pm 0.01$, and $\alpha$  ($1.12 \pm 0.03$) and $\mu$ ($0.37 \pm 0.04$; three sessions; Fig.~\ref{fig:sampling}I--K, green) were unchanged. Thus, at the scale of a single imaging field of view, the exponents measured in the data depend only weakly on how neurons are sampled in space, unlike those of a critical system with local interactions, even one that extends far beyond the field of view. Within the field of view, the correlations that drive the coarse-graining therefore depend only weakly on physical distance, as in the latent variable model, in which units are interchangeable.

\subsection{Scaling in the latent variable model requires a non-Gaussian firing rate distribution}

Population firing rate distributions in the model change with $\eta$ and $\varepsilon$, so we next asked what parameter combinations were biologically plausible. Because the model yields binary activation at each time step, the absolute firing rate depends on the time step size, which could be tuned arbitrarily. Thus, rather than matching the mean or variance of the distribution of firing rates in the model, we calculated the coefficient of variation (CV) of the firing rate distribution, which is independent of time step size.

\begin{figure}[!h]
\centering
\includegraphics[width=\linewidth]{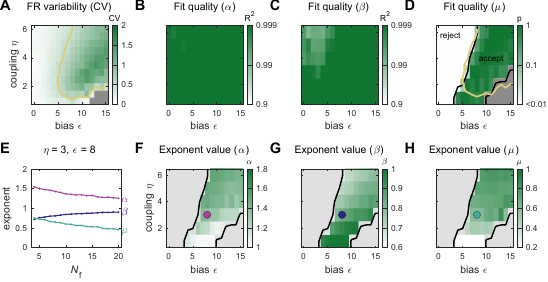}
\caption{\textbf{Firing-rate heterogeneity and scaling in the LV model.}
(\textit{A--D})~LV model at $N_f = 10$, across bias $\varepsilon$ and coupling $\eta$. (\textit{A})~Variability of firing rates across neurons (coefficient of variation, CV). Yellow contour, CV $= 0.48$, the lowest value observed in mouse Neuropixels recordings across brain areas and sessions (observed range $0.48$--$1.83$; Allen Brain Observatory Visual Coding dataset~\cite{siegleSurveySpikingMouse2021}). Dark grey, very sparse activity (CV undefined). (\textit{B, C})~Quality of the power-law fits of the variance (\textit{B}) and the free energy (\textit{C}) versus cluster size ($R^2$, logarithmic color scale from $0.9$ to $0.999$). (\textit{D})~$p$-value of the power-law test of the eigenvalue spectrum. Black contour, $p = 0.1$: a power law is accepted for $p > 0.1$ and rejected for $p < 0.1$. Yellow contour, as in (\textit{A}). Dark grey, test not possible.
(\textit{E})~$\alpha$ (magenta), $\beta$ (blue) and $\mu$ (teal) versus the number of latent variables $N_f$ ($\eta = 3$, $\varepsilon = 8$). Error bars, s.d.\ over four independent simulations.
(\textit{F--H})~$\alpha$ (\textit{F}), $\beta$ (\textit{G}) and $\mu$ (\textit{H}) at $N_f = 10$, across the parameter space of (\textit{A--D}), shown where the eigenvalue spectrum follows a power law ($p > 0.1$); light grey, power law rejected. Black contour, $p = 0.1$ as in (\textit{D}). Circle, $\eta = 3$, $\varepsilon = 8$, the parameters of (\textit{E}) and of Figs.~\ref{fig:prg} and~\ref{fig:sampling}.}
\label{fig:lv_tuning}
\end{figure}

For a reference to biologically plausible values, firing rate distributions across neurons were analyzed for multiple brain areas using extracellular recordings of spontaneous activity in the Allen Brain Observatory Visual Coding dataset~\cite{siegleSurveySpikingMouse2021} (Supplementary Table~\ref{SI-tab:cv_areas}). Consistent with previous observations~\cite{buzsaki_log-dynamic_2014}, firing-rate distributions were heavy-tailed, with positive skewness in every area ($0.76$ to $3.12$, Fig. ~\ref{SI-fig:skewness_supp}). Across recordings, CV ranged from $0.48$ to $1.83$ across areas. We mapped the CV of firing rates in the LV model across the bias $\varepsilon$ and the coupling $\eta$ at $N_f = 10$ (Fig.~\ref{fig:lv_tuning}A; see Fig. ~\ref{SI-fig:skewness_supp} for skewness map). Requiring CV $> 0.48$, the lowest value observed, restricts the relevant parameter regime to the region inside the contour line overlaid (yellow line, Fig.~\ref{fig:lv_tuning}A).  

To compare with the model parameters that generate scaling, we measured the quality of the power-law fits of the variance (Fig.~\ref{fig:lv_tuning}B), the free energy (Fig.~\ref{fig:lv_tuning}C), and the eigenvalue spectrum (Fig.~\ref{fig:lv_tuning}D). Fit quality for variance and free energy was assessed by $R^2$ on the linear fit on a log-log scale; because variance and free energy are estimated at logarithmically spaced points, this is a standard linear fit problem. The variance and the free energy were well fit by power laws across nearly the whole parameter range (Fig.~\ref{fig:lv_tuning}B,C). Fit quality for eigenvalue spectra was assessed by fitting the tail of the eigenvalue distribution and using surrogate models to determine whether a power-law model could be rejected~\cite{clauset2009powerlaw, liu2026power}. The parameter space generating plausible power-law eigenvalue spectra was more restrictive: a power law was accepted only for a certain range of $\varepsilon$ (bias) at each value of $\eta$ (green region between the black $p = 0.1$ contours; Fig.~\ref{fig:lv_tuning}D). At very low CV, the eigenvalue spectrum clearly resolves $N_f$ modes, which are separated by a gap from the remaining noise modes. As $\varepsilon$ increases, the firing rate distribution broadens (increasing CV and skewness), and these two parts of the spectrum begin to merge together . Eventually, increasing the bias ($\varepsilon$) results in most neurons firing very little, landing in the extremely low-firing regime where scaling is lost because neurons have no activity. Interestingly, the boundary for rejecting a power-law eigenvalue distribution largely coincided with the lower bound of the CV observed in the recordings (yellow contour; Fig.~\ref{fig:lv_tuning}A,D). Thus, setting the model to produce a realistic firing rate distribution also yielded scaling of the covariance matrix eigenvalue spectrum (as well as variance and free energy), without additional fine tuning.

Within the region in which the eigenvalue spectrum follows a power law, the exponents depend on the model parameters. Increasing the number of latent variables $N_f$ lowers $\alpha$ and $\mu$ and raises $\beta$ (Fig.~\ref{fig:lv_tuning}E), while increasing the coupling $\eta$ has the opposite effect of raising $\alpha$ and $\mu$ and lowering $\beta$. Scaling exponents are less sensitive to $\varepsilon$, and changing $\varepsilon$ at fixed $N_f$ and $\eta$ moves the systems out of the parameter region producing scaling (Fig.~\ref{fig:lv_tuning}F--H).

\subsection{Exponents from the LV model, but not the CP model, overlap with exponents from data}

\begin{figure}[!h]
\centering
\includegraphics[width=.95\linewidth]{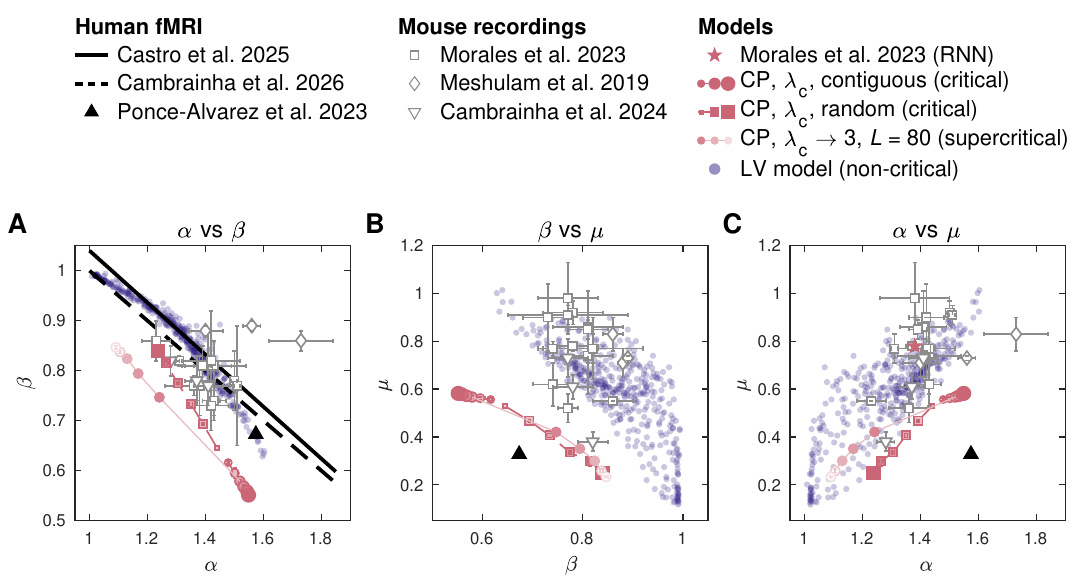}
\caption{\textbf{Exponents from the LV model overlap with empirically observed scaling exponents.} Blue, semi-transparent circles: LV model for $N_f \in \{7, 10, 13, 16, 19\}$, $\eta \in [1, 5.8]$ and $\varepsilon \in [3, 15]$, all parameter sets with a power-law eigenvalue spectrum ($p > 0.1$; Materials and Methods). Pink: contact process at $\lambda_c$ with contiguous (circles) and random (squares) sampling; marker size increases with system size ($L = 40$ to $226$, as in Fig.~\ref{fig:sampling}B--D). Light pink circles: contact process at $L = 80$ with contiguous sampling as $\lambda$ increases from $\lambda_c$ to $3$ (supercritical; lighter markers, larger $\lambda$). Mean $\pm$ s.d.\ over three simulations; open markers, power law for $\mu$ rejected in more than half of the simulations. Other symbols as in Fig.~\ref{fig:prg}~G--I. (\textit{A})~$\beta$ versus $\alpha$. (\textit{B})~$\mu$ versus $\beta$. (\textit{C})~$\mu$ versus $\alpha$.}
\label{fig:planes}
\end{figure}

We now turn to how well either model accounts for the range of exponents measured in experiments (Fig.~\ref{fig:planes}). Based on Figures~\ref{fig:sampling}~\&~\ref{fig:lv_tuning}, we simulated each model across a broad range of parameters (see Methods). The LV model covers the experimental exponents across all three pairs of exponents. Like the calcium imaging~\cite{meshulam2019}, electrophysiology~\cite{morales2023}, and fMRI data~\cite{castro2025,cambrainha_hierarchical_2026}, the $\beta-\alpha$ exponents from the LV lie close to $\beta = (3-\alpha)/2$ (Fig.~\ref{fig:planes}~A). A single fMRI estimate of $\mu$~\cite{ponce2023critical} lies below the range of the LV model exponents (Fig.~\ref{fig:planes}~B, C), while two of the hippocampal calcium imaging values~\cite{meshulam2019} lie at larger $\alpha$ than the model reaches (Fig.~\ref{fig:planes}~A, C).

The contact process, in contrast, traces a narrow trajectory with system size for each sampling scheme (Fig.~\ref{fig:planes}, pink). With contiguous sampling, $\beta$ lies below both the LV model and the mouse recordings~\cite{morales2023} at all system sizes (Fig.~\ref{fig:planes}~A, B). With random sampling, $\beta$ moves into the range of the data as the system grows (Fig.~\ref{fig:planes}~A), but $\mu$ then falls below nearly all of the mouse recordings (Fig.~\ref{fig:planes}~B, C). Away from the critical point (as $\lambda$ increases from $\lambda_c$ to 3), its exponents move toward the trivial values. Experimental exponents thus overlap extensively with the LV model, but much less with the finite-size and sampling variation of the critical model.

\begin{figure}[!h]
\centering
\includegraphics[width=0.96\linewidth]{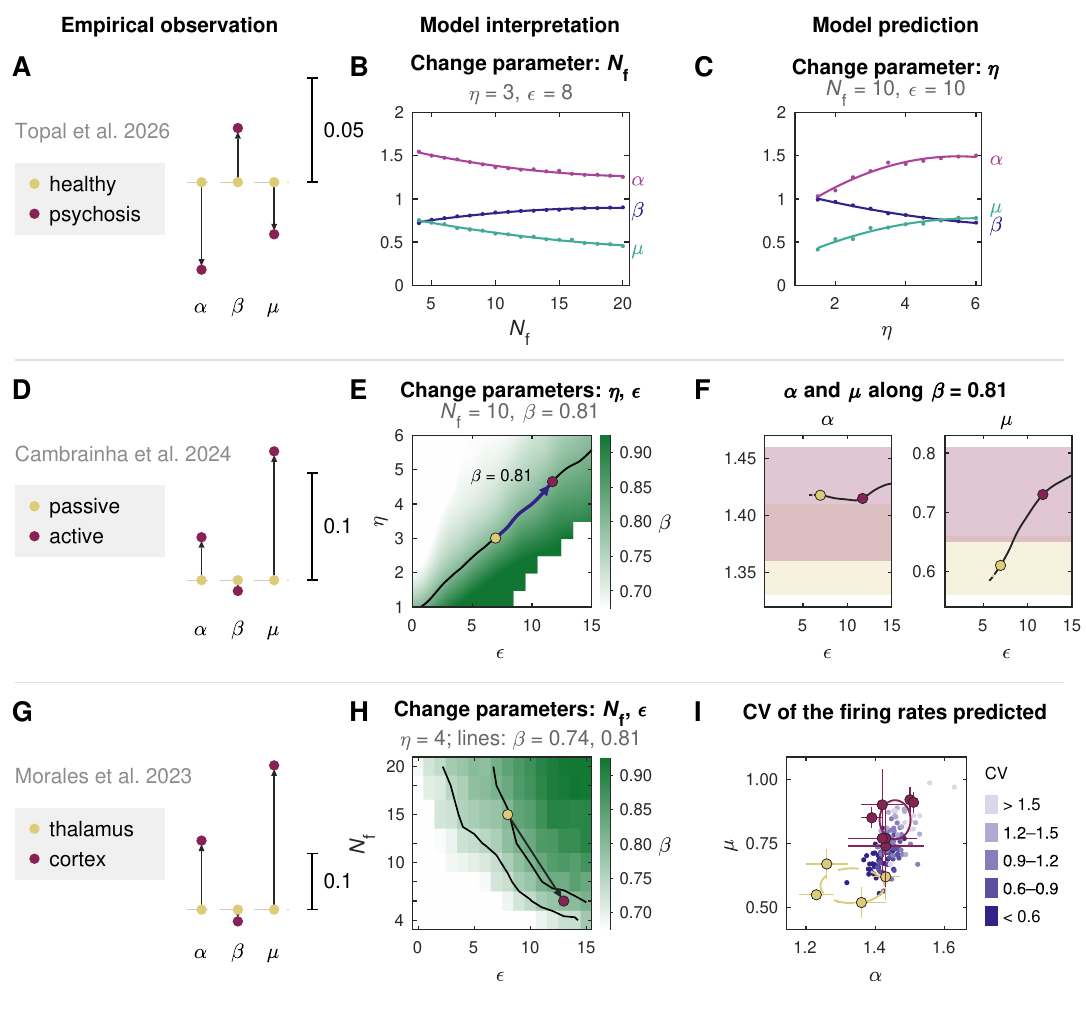}
\caption{\textbf{Interpreting changes in exponents across experimental conditions.}
Each row compares two conditions: the reference condition (healthy, passive, thalamus) is shown in gold and the other condition (psychosis, active, cortex) in purple.
\textbf{A, D, G}, Observed changes in $\alpha$, $\beta$ and $\mu$ between psychosis and healthy controls (A;~\cite{topal2026psychosis}), passive and active states (D;~\cite{cambrainha2024criticality}), and thalamus and cortex (G;~\cite{morales2023}). Dots, group values relative to the reference condition; arrows, change; vertical bar, scale.
\textbf{B}, Exponents of the LV model as a function of the number of latent variables $N_f$ ($\eta = 3$, $\varepsilon = 8$; mean $\pm$ s.d. over four random seeds). Increasing $N_f$ moves $\alpha$, $\beta$ and $\mu$ in the observed directions.
\textbf{C}, Exponents of the LV model as a function of the coupling $\eta$ ($N_f = 10$, $\varepsilon = 10$). Decreasing $\eta$ gives the same pattern of changes as increasing $N_f$.
\textbf{E}, $\beta$ of the LV model in the $(\varepsilon, \eta)$ plane at fixed $N_f = 10$ (simulation grid upsampled by a penalized least-squares fit). Black line, $\beta = 0.81$. Dots, points on this line where $\mu$ matches the passive and active states; blue arrow, path between them.
\textbf{F}, $\alpha$ and $\mu$ along the $\beta = 0.81$ line in E. Shaded bands, observed values (mean $\pm$ error) in the passive (gold) and active (purple) states. Moving along a line of constant $\beta$ reproduces the observed increase in $\mu$ while $\alpha$ stays within the observed range.
\textbf{H}, $\beta$ of the LV model in the $(\varepsilon, N_f)$ plane at fixed $\eta = 4$, shown where the eigenvalue spectrum is consistent with a power law ($p > 0.1$). Black lines, $\beta = 0.74$ and $\beta = 0.81$, bounding the observed range ($0.745$--$0.812$). Arrow, from the parameter set closest to thalamus to the one closest to cortex in $(\alpha, \mu)$; reproducing this change requires change of $N_f$ and $\varepsilon$.
\textbf{I}, $\mu$ versus $\alpha$ for all simulated parameter sets with $\beta$ in the observed range, colored by the coefficient of variation (CV) of the firing rates. Ellipses, mean $\pm$ s.d. across thalamic nuclei (dashed, gold) and cortical areas (solid, purple); dots, individual brain areas from~\cite{morales2023} ($\pm\sigma$): thalamic nuclei LGd, LP, MG and PO (gold), and cortical areas ACA, MOp, MOs, ORB, PL, SSp and VISp (purple) (Supplementary Table~\ref{SI-tab:regions}). The model predicts higher firing-rate CV in cortex than in thalamus.}
\label{fig:params}
\end{figure}

Beyond explaining the range of exponents observed in experiment, the LV model gives an interpretation of differences in exponents. Exponents shift with how activity is measured, including the time bin~\cite{liMeasurementEffectsCritical2026,calvo2026}, calcium indicator dynamics and deconvolution~\cite{liMeasurementEffectsCritical2026} and the number of recorded neurons~\cite{liu2026power,briguglioPlacecellHeterogeneityUnderlies2026}. These effects are challenging to control for, but exponents may be compared within the same dataset or under the same processing routines. We now examine differences in exponents observed under such conditions.

\subsubsection{Differences between control and patient groups}
Scaling exponents have been estimated from whole-brain fMRI in patients with early psychosis and in healthy controls~\cite{topal2026psychosis}. A significant group-level decrease in $\alpha$ and $\mu$ accompanied a significant increase in $\beta$ in a patient population compared to healthy controls (Fig.~\ref{fig:params}A). In the LV model, increasing the number of latent variables $N_f$ at fixed $\eta$ and $\varepsilon$ changes all three exponents together. The pattern of difference ($\Delta(\alpha, \beta, \mu) = (-, +, -)$) observed between patient and control populations occurs when the intrinsic dimensionality increases (Fig.~\ref{fig:params}B). The same pattern can be observed when the strength of coupling $\eta$ decreases (Fig.~\ref{fig:params}C). Either parameter change indicates higher levels of noise in activity in patients with early psychosis compared to healthy controls.

\subsubsection{Differences between active and passive phase}
Changes in exponents within a neural population have been observed under differing experimental conditions, such as ``passive'' or ``active'' phases of an experiment~\cite{cambrainha2024criticality}. In these experiments, V1 activity was monitored in mice during passive stimulation and active task performance. Between active and passive phases, the free energy scaling exponent $\beta$ remained nearly constant ($\beta=0.77 \pm 0.04$ in active vs. $\beta =0.78 \pm 0.04$ in passive; Fig.~\ref{fig:params}D). This cannot be explained by changing $N_f$ alone, as any change in $N_f$ changes all three exponents together (Fig.~\ref{fig:params}B). We therefore fixed $N_f = 10$ and followed a contour of constant $\beta$ ($\beta = 0.81$, within the uncertainty of the observed values) in the $(\varepsilon, \eta)$ plane (Fig.~\ref{fig:params}E). Along this contour,  we found points at which $\mu$ matched the passive and the active states and $\alpha$ stayed within the observed range (Fig.~\ref{fig:params}F). Moving from passive to active point (dots, Fig.~\ref{fig:params}E) could be achieved by increasing both $\eta$ and $\epsilon$ at fixed $N_f$, indicating a stronger coupling (higher $\eta$) to informative variables with sparser activations (higher $\epsilon$). 

\subsubsection{Differences between thalamus and cortex}
Analysis of scaling from Neuropixels recordings across multiple brain areas showed that thalamic areas had lower $\alpha$ ($\Delta\alpha = -0.12$) and markedly lower $\mu$ ($\Delta\mu = -0.26$) than cortical areas, with nearly identical $\beta$ ($\Delta\beta = +0.02$)~\cite{morales2023} (Fig.~\ref{fig:params}G; Supplementary Table~\ref{SI-tab:regions}). Here we compared four thalamic nuclei (LGd, LP, MG and PO) with seven cortical areas (ACA, MOp, MOs, ORB, PL, SSp and VISp); differences are between the inverse-variance weighted means across areas in each group. The large change in $\alpha$ at fixed $\beta$ requires a change in both $N_f$ and $\varepsilon$ (Fig.~\ref{fig:params}H). Selecting models from all simulations that yielded free energy scaling exponent $\beta$ within the observed range ($0.745$--$0.812$), we found both ``cortex''-like and ``thalamus''-like $(\alpha, \mu)$ pairs (Fig.~\ref{fig:params}H, I): cortex with lower $N_f$ and higher $\varepsilon$, and thalamus with higher $N_f$ and lower $\varepsilon$. A consequence of this shift in parameters is that the firing rate distributions for ``thalamus''-type parameters have lower CV than for ``cortex''-type parameters (Fig.~\ref{fig:params}I), consistent with the distributional changes observed in an independent set of recordings~\cite{siegleSurveySpikingMouse2021} in thalamus and cortex (Supplementary Table~\ref{SI-tab:cv_areas}): there, the mean CV ranged from $0.51$ to $0.72$ across thalamic areas and from $0.98$ to $1.45$ across visual cortical areas.

Could these trends also be explained by the contact process model? The qualitative shifts in $\alpha, \beta, \mu$ in the fMRI study (Fig.~\ref{fig:params}A) occur by moving into the super-critical regime ($\lambda > \lambda_c$). However, changes in $\alpha$ and $\mu$ at fixed $\beta$ do not occur under changes in $\lambda$ or with finite-size effects (Fig.~\ref{fig:planes}). Thus, the CP model could not account for the differences between passive and active conditions and between thalamic and cortical areas under finite-size effects or changing the distance to criticality.

\section{Discussion}
In summary, a simple model quantitatively explains scaling behavior under pRG analysis across multiple studies~\cite{meshulam2019,morales2023,ponce2023critical,castro2025,cambrainha_hierarchical_2026,cambrainha2024criticality,topal2026psychosis}. The model rests on random and distributed coupling to latent sources and requires tuning to the regime where a few neurons fire frequently and most neurons fire very little. Both properties, low intrinsic dimensionality and a sparse firing distribution, are widely observed in the brain~\cite{buzsaki_log-dynamic_2014, gaoSimplicityComplexityBrave2015} and recently reported in large-language and vision models~\citep{ansuini2019intrinsic,li2022lazy,sun2024massive}. By contrast, a candidate critical model, a contact process in 2D, could not account for exponents across experiments through sampling effects or parameter tuning. 

Sampling effects also exposed a basic difficulty in comparing local critical models with neural data. In newly analyzed recordings from visual cortex and hippocampus~\cite{pachitariu2026critical}, we found the pRG exponents depended only weakly on whether neurons were sampled from a contiguous block or at random from the field of view, inconsistent with the critical CP at realistic network sizes, but consistent with the LV model. Exponents in the CP depend on the interaction geometry~\cite{nicoletti2020}, and the connectivity in biological networks is far more complex than the CP's local coupling. Different recording methods sample space in different ways: fMRI samples millimeter-scale volumes across the whole brain, calcium imaging densely samples a plane at single-cell resolution, and Neuropixels probes sample along a one-dimensional track. Each method may therefore shift the exponents in a way that cannot be predicted without knowing the interaction structure. For these reasons, the CP model may offer little help in explaining or predicting pRG exponents in neural recordings, consistent with reports that DP exponents do not match avalanche statistics across cortical states and organisms~\cite{fontenele2019criticality}.

Moreover, we and others have shown that scaling exponents from pRG analysis in the CP model can be obtained even when the model is super-critical~\cite{nicoletti2020}, and where this critical point is depends on the interaction structure~\cite{dorogovtsevCriticalPhenomenaComplex2008}. Thus, without knowing the interaction structure, it becomes difficult even to know the distance from criticality. Any finite data can be explained by many possible models~\cite{chater_simplicity_2003}, and so presuming a structure for the network may not be the best approach for understanding the statistics of the observations. On the other hand, the LV model, an effective model that is built based on the phenomena, does not depend on the details of the network. The LV model can be an effective description of a critical system at the scale of the recordings. For instance, in random networks tuned close to the edge of instability, a few slow collective modes dominate the covariance and reproduce exponents similar to those measured in the mouse brain~\cite{morales2023}. Such modes may act as shared inputs to all recorded neurons, which is the role of the latent variables. 

The latent variable framework also offers a concrete reading of differences between areas. In the recordings analyzed here~\cite{pachitariu2026critical}, $\alpha$ and $\beta$ in CA1 were closer to their trivial values than in V1. The original study found a power-law spectrum of shared variance in V1 but not in CA1, using shared-variance component analysis (SVCA)~\cite{pachitariu2026critical}. The methods differ in how variance is identified: pRG analyzes eigenvalues of covariance matrices of clusters of correlated neurons, while SVCA analyzes the variance of shared modes in a population. The scaling found in hippocampus under pRG suggests a weakly correlated population, which would lead to loss of structure in shared population modes and subsequent loss of the power-law distribution. Lack of scaling in hippocampus is not a general finding, however. Both Meshulam and colleagues~\cite{meshulam2019} and Morales and colleagues~\cite{morales2023} found robust pRG scaling in hippocampus, in separate datasets~\cite{gauthierDedicatedPopulationReward2018, steinmetz2019distributed}, acquired during task performance, rather than the spontaneous activity analyzed in~\cite{pachitariu2026critical}. In another example of behavior-state differences in scaling, exponents during passive stimulation rather than active behavior are closer to trivial values, as we saw with our analysis of exponent shifts (Fig.~\ref{fig:params}). Further experimental data and more careful comparison of pRG, SVCA, and other methods of shared variance analysis, are needed to test how scaling exponents depend on behavioral state. 

In multiple ways, the LV model is wrong. Neither anatomical connectivity~\cite{ohMesoscaleConnectomeMouse2014,songHighlyNonrandomFeatures2005} nor functional representations~\cite{raposo_category-free_2014,ohkiFunctionalImagingCellular2005} are random in the brain, making the assumption of random and distributed representations of latent variables among otherwise independent neurons unjustified. Yet, it provides a quantitative null model that identifies which properties of population activity depend on such structure and which do not. For explaining scaling behavior observed across a wide range of studies of mice and humans, this wrong model is surprisingly useful.

\section{Materials and Methods}
\label{sec:methods}

\subsection{Dynamic latent variable model}
The model has previously been described in detail~\cite{morrell2021,morrellNeuralCriticalityEffective2024} and we briefly summarize the setup here. In the LV model, the activity of each neuron is driven by a set of shared, unobserved latent fields rather than by direct neuron-to-neuron interactions. Conditioned on the instantaneous values of the latent variables, neurons are independent, and the conditional probability of a population state $\{s_i\}$ is
\begin{equation}
P\!\left(\{s_i\}\mid\{h_m\}\right) = \frac{1}{Z\!\left(\{h_m\}\right)}\,e^{-H(\{s_i\},\{h_m\})},
\end{equation}
where $H = \eta \sum_{i,m}^{N,N_f}J_{im}h_ms_i + \varepsilon \sum_i s_i$, $\eta$ controls the coupling strength between neurons and latent variables, and $\varepsilon$ sets the intrinsic bias of the neurons toward silence, $J_{im}\sim N(0, 1)$ is the random connectivity matrix where the elements are Gaussian-distributed.
Each latent variable evolves as an Ornstein--Uhlenbeck (OU) process with a timescale much longer than the neuronal update timescale ($\tau = 100\,dt$). Neuron states are updated according to $\operatorname{sigmoid}(-\Delta H)$. Before applying the coarse-graining analysis, simulated activity is binned at a resolution of $\Delta t$. Tuning results were similar for $\Delta t$ up to $\tau$; exponent dependence for a single parameter set on $\Delta t$ was previously examined~\cite{liMeasurementEffectsCritical2026}. Together with the number of latent variables $N_f$, these parameters fully specify the model. Simulation parameters are given in Supplementary Table~\ref{SI-tab:simulation_parameters}.

For Fig.~\ref{fig:sampling}, the full population of $N = L^2$ neurons was generated and placed on an $L\times L$ grid in index order; because couplings are drawn independently for each neuron, this placement introduces no spatial structure. For Fig.~\ref{fig:lv_tuning}E and Fig.~\ref{fig:params}B, $\eta = 3$, $\varepsilon = 8$ and $N_f$ from 4 to 20. For Fig.~\ref{fig:params}C, $N_f = 10$, $\varepsilon = 10$ and $\eta$ from 1 to 6. For Fig.~\ref{fig:lv_tuning}, $N_f = 10$ and $\varepsilon \in \{0, 1, \ldots, 15\}$, with $\eta \in \{1, 1.5, \ldots, 6\}$ in Fig.~\ref{fig:lv_tuning}A and $\eta \in \{1, 2, \ldots, 6\}$ in Fig.~\ref{fig:lv_tuning}B--D, F--H. For Fig.~\ref{fig:params}H, $\eta = 4$, $N_f \in \{4, 6, 8, 10, 12, 15, 18, 20\}$ and $\varepsilon \in \{0, 1, \ldots, 15\}$. For Fig.~\ref{fig:planes} and Fig.~\ref{fig:params}E, F, I, the model was simulated for $N_f \in \{7, 10, 13, 16, 19\}$, $\eta \in \{1, 1.6, \ldots, 5.8\}$ and $\varepsilon \in \{3, 4, \ldots, 15\}$ (Fig.~\ref{fig:params}E, F: $N_f = 10$), with $N_{\text{total}} = 2000$ neurons of which $N = 1024$ were analyzed; parameter sets with fewer than 256 active neurons were excluded, and all parameter sets with a power-law eigenvalue spectrum ($p > 0.1$) are shown. In all analyses, units with fewer than six active time bins were excluded.

\subsection{Contact process}
The contact process was simulated in continuous time on an $L \times L$ square lattice with periodic boundary conditions and four nearest neighbors. Each active site becomes inactive at rate 1; each inactive site becomes active at rate $(\lambda/4)\,n_a$, where $n_a$ is the number of its active neighbors. We used an event-driven (Gillespie) algorithm in which an active site is chosen at random and either recovers, with probability $1/(1+\lambda)$, or attempts to activate a randomly chosen neighbor; the time between events is exponentially distributed with total rate $(1+\lambda)n$, where $n$ is the number of active sites. The critical point was set to $\lambda_c = 1.64877$~\cite{dickman1999reweighting}; supercritical simulations (Fig.~\ref{fig:planes}) used $\lambda$ between $\lambda_c$ and $3$ at $L = 80$.

Because every finite lattice eventually reaches the absorbing (inactive) state, we sampled the quasi-stationary state using the quasi-stationary method~\cite{deOliveira2005quasistationary}: whenever the last active site would become inactive, the configuration is replaced by one drawn at random from a reservoir of 100 previously visited active configurations, which is refreshed at rate 1.

The duration of the initial transient was determined for each simulation by running two copies in parallel, one started from a fully active lattice and one from a sparsely active lattice (density 0.01, at least 10 active sites). The two copies were taken to have converged at time $t_\times$ when the mean density of the upper copy over the window $[t/2, t]$ exceeded that of the lower copy by less than 2\%. Recording started at $2t_\times$ (at least 20 time units), and the record length was $100\,t_\times$, restricted to between $5\times10^3$ and $10^5$ time units. Each record consisted of $3\times10^4$ evenly spaced samples of the binary site states, matching the number of time bins of the LV model. Each condition was simulated three times with independent random seeds.

\subsection{Sampling of units}
In all analyses, the pRG was applied to 1024 units. \emph{Random sampling} (Figs.~\ref{fig:prg}~B--D and \ref{fig:sampling}; LV model in Figs.~\ref{fig:params} and \ref{fig:planes}): 1024 units drawn uniformly at random without replacement from the full population. \emph{Contiguous sampling}: in Fig.~\ref{fig:sampling}, contiguous $32 \times 32$ blocks (for $L = 80$, centered at $x \in \{8, 24, 40, 56, 72\}$ and $y \in \{24, 56\}$, with periodic boundaries); in Fig.~\ref{fig:planes}, the contact process at $\lambda_c$ used the samples of Fig.~\ref{fig:sampling}, and the supercritical contact process ($L = 80$) used contiguous sampling. The same 10 random draws were used for both models in Fig.~\ref{fig:sampling}B--D. \emph{field of view sampling} (Fig.~\ref{fig:sampling}E--G): the contact process at $\lambda_c$ was simulated on lattices with $L = 80, 160, 320, 640$, with the record length fixed at $10^5$ time units for every $L$ so that the sampling interval did not change with $L$. Around each of two centers, at $(L/4, L/4)$ and $(3L/4, 3L/4)$, we analyzed the contiguous $32 \times 32$ block and 1024 sites drawn at random within the $W \times W$ field of view with the same center ($W = 80$ in Fig.~\ref{fig:sampling}E--G; $W = 48, 64, 80, 96$ were simulated); exponents were averaged over the two centers, and each $L$ was simulated three times.

We could extract 16 sessions from the public data~\cite{pachitariu2026data}, 13 of them from V1 (5 sessions) or CA1 (8 sessions). The sampling analysis requires the position of each neuron in the field of view, which was available for 6 of these 13 sessions (3 in V1, with 5431-9247 neurons, and 3 in CA1, with 4061-6669 neurons); only these sessions were analyzed.

\subsection{pRG analysis}
\label{subsec:prg_analysis}

The phenomenological renormalization group (pRG) adapts the idea of coarse-graining from renormalization group to neural data. Rather than pair based on interactions, pairs of neurons are merged into clusters by maximum pairwise correlation, and the statistical properties of cluster activity are calculated as a function of the size of the cluster $K$~\cite{meshulam2019} (Fig.~\ref{fig:prg}A--D). We computed the variance of the cluster activity ($\sigma_K^2 \sim K^\alpha$), the free energy of collective silence ($F(K) \sim K^\beta$, where $F = -\ln P_{\mathrm{silence}}$), and the eigenvalue spectrum of the covariance matrix of neurons in a cluster ($\lambda \sim (r/K)^{-\mu}$). Each statistic is averaged across clusters, then scaling relationships are fit. 

Three exponents ($\alpha$, $\beta$ and $\mu$) reflect only the spatial organization in the population. A fourth, dynamic scaling exponent tracks scaling of the time constant of the cluster autocorrelation with $K$ ($\tau_K \sim K^{\tilde{z}}$). Recording methods differ by three orders of magnitude in temporal resolution ($10^{-3}$ s for spiking data, $10^0$ s for fMRI), so we do not analyze dynamic scaling.

The goodness of the power-law fit of $\mu$ based on a bootstrap test~\cite{clauset2009powerlaw} adapted to pRG scaling in neural data~\cite{liu2026power}.

\subsection{Exponents from published studies}
Exponents for mouse brain areas were taken from Table~S2 of ref.~\cite{morales2023}, computed from the recordings of ref.~\cite{steinmetz2019distributed}. From Figs.~\ref{fig:prg} and~\ref{fig:planes} we excluded the two areas (BLA and LGd) in which a power-law distribution of covariance eigenvalues was not favored over an exponential ($p > 0.05$), leaving 14 areas (Supplementary Table~\ref{SI-tab:morales}). The comparison between thalamus and cortex (Fig.~\ref{fig:params}G--I) used four thalamic nuclei (LGd, LP, MG and PO) and seven cortical areas (ACA, MOp, MOs, ORB, PL, SSp and VISp), with group values given by inverse-variance weighted means across areas (Supplementary Table~\ref{SI-tab:regions}). For the large participant pool examined in ref.~\cite{castro2025}, we include the trend line in $\alpha$--$\beta$ space only (Fig.~\ref{fig:prg}G), as individual exponents were not reported and covariance scaling $\mu$ was not examined.

\backmatter

\bmhead{Data availability}
The spontaneous spiking activity analyzed in this study is from the publicly available Allen Institute Visual Coding Neuropixels dataset~\cite{siegleSurveySpikingMouse2021}. The two-photon calcium imaging recordings from mouse V1 and CA1 are from ref.~\cite{pachitariu2026critical}.



\bibliography{reference}

\clearpage
\addtocontents{toc}{\protect\setcounter{tocdepth}{2}}
\setcounter{figure}{0}
\setcounter{table}{0}
\setcounter{section}{0}            
\renewcommand{\theHsection}{S\arabic{section}}
\setcounter{equation}{0}
\renewcommand{\figurename}{Supplementary Fig.}
\renewcommand{\tablename}{Supplementary Table}
\renewcommand{\theHfigure}{S\arabic{figure}}
\renewcommand{\theHtable}{S\arabic{table}}
\renewcommand{\theHequation}{S\arabic{equation}}
\makeatletter
\let\@origlabel\label
\renewcommand{\label}[1]{\@origlabel{#1}\@origlabel{SI-#1}}
\let\@origltxlabel\ltx@label            
\renewcommand{\ltx@label}[1]{\@origltxlabel{#1}\@origltxlabel{SI-#1}}
\makeatother
\renewcommand{\bibliographystyle}[1]{}
\renewcommand{\bibliography}[1]{}

\begin{center}
  {\Large\bfseries Supplementary Information}\\[10pt]
  {\large\bfseries A simple origin for diverse scaling laws in neural activity}\\[10pt]
\end{center}

\vspace{6pt}
\hrule
\renewcommand{\contentsname}{\normalsize Contents}
\tableofcontents
\vspace{6pt}
\hrule

\clearpage
\begin{table}[ht!]
\centering
\caption{\textbf{Scaling exponents of mouse brain areas used in this study.} Exponents are from Table~S2 of ref.~\cite{morales2023}, computed from the recordings of ref.~\cite{steinmetz2019distributed}; values are means $\pm$ s.d.\ across experiments. $p$, significance of the likelihood-ratio test of a power-law against an exponential distribution of covariance eigenvalues, as reported in ref.~\cite{morales2023}. $^{\dagger}$Areas in which the power law was not favored ($p > 0.05$); these two areas are not shown in Figs.~1 and~4 of the main text, which show the remaining 14 areas. The comparison in Fig.~5G--I of the main text uses the cortical and thalamic areas only.}
\label{tab:morales}
\small
\resizebox{\linewidth}{!}{%
\begin{tabular}{l l c c c c c}
\toprule
Area & Abbrev. & $\alpha$ & $\beta$ & $\mu$ & $p$ & Group in Fig.~5 \\
\midrule
\multicolumn{7}{l}{\textit{Cortex}} \\
Anterior cingulate area     & ACA  & $1.43 \pm 0.11$ & $0.81 \pm 0.05$ & $0.74 \pm 0.16$ & $<0.01$ & Cortex \\
Primary motor area          & MOp  & $1.50 \pm 0.01$ & $0.78 \pm 0.06$ & $0.92 \pm 0.05$ & $<0.01$ & Cortex \\
Secondary motor area        & MOs  & $1.39 \pm 0.03$ & $0.81 \pm 0.04$ & $0.85 \pm 0.04$ & $<0.01$ & Cortex \\
Orbital area                & ORB  & $1.43 \pm 0.02$ & $0.74 \pm 0.03$ & $0.77 \pm 0.03$ & $<0.01$ & Cortex \\
Prelimbic area              & PL   & $1.42 \pm 0.10$ & $0.82 \pm 0.10$ & $0.77 \pm 0.13$ & $<0.01$ & Cortex \\
Primary somatosensory area  & SSp  & $1.51 \pm 0.01$ & $0.77 \pm 0.12$ & $0.91 \pm 0.04$ & $<0.01$ & Cortex \\
Primary visual area         & VISp & $1.42 \pm 0.06$ & $0.73 \pm 0.05$ & $0.90 \pm 0.14$ & $<0.01$ & Cortex \\
\midrule
\multicolumn{7}{l}{\textit{Thalamus}} \\
Lateral posterior nucleus   & LP   & $1.36 \pm 0.07$ & $0.77 \pm 0.02$ & $0.52 \pm 0.06$ & $<0.01$ & Thalamus \\
Medial geniculate complex   & MG   & $1.23 \pm 0.05$ & $0.86 \pm 0.04$ & $0.55 \pm 0.00$ & $<0.01$ & Thalamus \\
Posterior complex           & PO   & $1.43 \pm 0.04$ & $0.74 \pm 0.04$ & $0.62 \pm 0.09$ & $<0.01$ & Thalamus \\
Dorsal lateral geniculate complex$^{\dagger}$ & LGd & $1.26 \pm 0.06$ & $0.82 \pm 0.06$ & $0.67 \pm 0.06$ & $0.86$ & Thalamus \\
\midrule
\multicolumn{7}{l}{\textit{Other}} \\
Cornu ammonis               & CA1  & $1.37 \pm 0.02$ & $0.78 \pm 0.05$ & $0.78 \pm 0.02$ & $<0.01$ & -- \\
Caudoputamen                & CP   & $1.38 \pm 0.12$ & $0.77 \pm 0.06$ & $0.98 \pm 0.15$ & $<0.01$ & -- \\
Lateral septal nucleus      & LS   & $1.41 \pm 0.08$ & $0.81 \pm 0.07$ & $0.86 \pm 0.15$ & $0.05$  & -- \\
Superior colliculus, intermediate gray layer & SCig & $1.31 \pm 0.01$ & $0.82 \pm 0.01$ & $0.77 \pm 0.06$ & $<0.01$ & -- \\
Basolateral amygdalar nucleus$^{\dagger}$ & BLA & $1.25 \pm 0.02$ & $0.87 \pm 0.03$ & $0.82 \pm 0.00$ & $0.12$ & -- \\
\bottomrule
\end{tabular}}
\tocitem{Supplementary Table 1: Scaling exponents of mouse brain areas}
\end{table}

\begin{table}[!ht]
  \centering
  \caption{\textbf{Group-averaged pRG scaling exponents in mouse Neuropixels
    recordings.} Inverse-variance weighted means of $\alpha$, $\beta$ and
    $\mu$ over the $n$ areas in each group, computed from the per-area
    values in Supplementary Table~\ref{tab:morales} (data from
    ref.~\cite{morales2023}). Each area is weighted by $w = 1/u^{2}$ with
    $u = \sqrt{\sigma^{2} + \mathrm{MAE}^{2}}$, where $\sigma$ is the
    s.d.\ across experiments and MAE the mean absolute error reported in
    Table~S2 of ref.~\cite{morales2023}. Uncertainties are standard
    errors of the weighted mean, $1/\sqrt{\sum w}$, multiplied by the Birge
    ratio $\sqrt{\chi^{2}/\mathrm{dof}}$ (dof $= n - 1$) where it exceeds 1
    (entries marked $^{\dagger}$). Unweighted means are given in
    parentheses. `Other regions' comprises amygdala, hippocampus, striatum,
    septum and superior colliculus.}
  \label{tab:regions}
  \resizebox{\linewidth}{!}{%
  \begin{tabular}{l l c c c c}
    \toprule
    Group & Areas & $n$ & $\langle\alpha\rangle$ & $\langle\beta\rangle$ & $\langle\mu\rangle$ \\
    \midrule
    Cortex   & ACA, MOp, MOs, ORB, PL, SSp, VISp & 7
             & $1.457 \pm 0.018^{\dagger}$ & $0.767 \pm 0.022$ & $0.842 \pm 0.028^{\dagger}$ \\
             & & & (1.443) & (0.780) & (0.837) \\
    \addlinespace
    Thalamus & LGd, LP, MG, PO & 4
             & $1.334 \pm 0.051^{\dagger}$ & $0.788 \pm 0.024^{\dagger}$ & $0.585 \pm 0.034$ \\
             & & & (1.320) & (0.798) & (0.590) \\
    \addlinespace
    Other regions & BLA, CA1, CP, LS, SCig & 5
             & $1.317 \pm 0.027^{\dagger}$ & $0.820 \pm 0.025$ & $0.817 \pm 0.027$ \\
             & & & (1.344) & (0.810) & (0.842) \\
    \bottomrule
  \end{tabular}}
\tocitem{Supplementary Table 2: Group-averaged pRG scaling exponents}
\end{table}

\begin{table}[!ht]
  \centering
  \caption{\textbf{Coefficient of variation of firing rates across brain areas
    in the Allen Visual Coding Neuropixels recordings.} CV and skewness of
    firing rates across neurons during spontaneous activity
    (ref.~\cite{siegleSurveySpikingMouse2021}) were computed for each
    recording and then averaged over the $n$ recordings of each area; s.d.\
    and range are over recordings. Areas with a single recording have no
    s.d.\ or range.}
  \label{tab:cv_areas}
  \resizebox{\linewidth}{!}{%
  \begin{tabular}{l l c c c c c c}
    \toprule
    Group & Area & $n$ & CV (mean $\pm$ s.d.) & CV (median) & CV (range) & Skewness & Rate (Hz) \\
    \midrule
    Thalamus & SGN    &  1 & $0.51$          & 0.51 & --        & 0.76 & 6.3 \\
             & PO     &  1 & $0.53$          & 0.53 & --        & 1.03 & 8.2 \\
             & LP     &  7 & $0.61 \pm 0.10$ & 0.61 & 0.48--0.75 & 1.02 & 7.5 \\
             & LGd    &  4 & $0.64 \pm 0.15$ & 0.60 & 0.52--0.84 & 1.33 & 10.7 \\
             & MGv    &  1 & $0.72$          & 0.72 & --        & 2.57 & 6.1 \\
    \addlinespace
    Midbrain & APN    &  5 & $0.99 \pm 0.13$ & 0.95 & 0.81--1.15 & 1.05 & 16.9 \\
    \addlinespace
    Hippocampal & ProS &  1 & $0.83$          & 0.83 & --        & 1.86 & 6.9 \\
    formation   & SUB  &  1 & $0.90$          & 0.90 & --        & 0.98 & 15.1 \\
                & CA1  & 18 & $1.10 \pm 0.17$ & 1.07 & 0.79--1.48 & 2.64 & 7.3 \\
                & DG   &  2 & $1.33 \pm 0.31$ & 1.33 & 1.11--1.55 & 2.97 & 6.7 \\
    \addlinespace
    Visual   & VISli  &  2 & $0.98 \pm 0.08$ & 0.98 & 0.92--1.03 & 1.36 & 5.5 \\
    cortex   & VISmma &  3 & $1.04 \pm 0.11$ & 1.06 & 0.92--1.14 & 1.61 & 4.5 \\
             & VIS    &  1 & $1.05$          & 1.05 & --        & 1.79 & 4.5 \\
             & VISal  & 10 & $1.10 \pm 0.16$ & 1.11 & 0.82--1.37 & 2.34 & 4.9 \\
             & VISpm  &  7 & $1.11 \pm 0.18$ & 1.08 & 0.86--1.41 & 1.80 & 5.3 \\
             & VISp   & 17 & $1.24 \pm 0.19$ & 1.20 & 0.98--1.59 & 2.08 & 5.2 \\
             & VISam  & 11 & $1.24 \pm 0.29$ & 1.13 & 0.88--1.63 & 2.47 & 5.6 \\
             & VISl   &  6 & $1.28 \pm 0.26$ & 1.29 & 0.88--1.61 & 3.12 & 5.2 \\
             & VISrl  &  3 & $1.45 \pm 0.32$ & 1.27 & 1.26--1.83 & 2.90 & 5.2 \\
    \addlinespace
    Unassigned & grey &  1 & $0.63$          & 0.63 & --        & 0.50 & 6.7 \\
    \midrule
    All      &        & 102 & $1.08 \pm 0.29$ & 1.08 & 0.48--1.83 & 2.10 & 6.7 \\
    \bottomrule
  \end{tabular}}
\tocitem{Supplementary Table 3: Coefficient of variation of firing rates across brain areas}
\end{table}

\begin{table}[!ht]
\centering
\caption{\textbf{Simulation parameters of the dynamic latent variable model.} Figure numbers refer to the main text.}
\label{tab:simulation_parameters}
\small
\begin{tabular}{l p{4.0cm} p{5.0cm} p{5.0cm}}
\toprule
Parameter & Figs.~1, 2, 4, 5 & Fig.~3 & Description \\
\midrule
$dt$ & $0.02$ & $0.01$ & Time step\\
$\tau$ & $2$ & $1$ & Latent variable time constant \\
$N_f$ & $10$ ($4$--$20$ in Fig.~5B, C, H; $7$--$19$ in Figs.~4, 5I) & $10$ ($4$--$20$ in E) & Number of latent fields \\
$\eta$ & $3$ ($1$:$0.6$:$6$ in Figs.~5, 4) & $1$:$0.5$:$6$ (A); $1$:$1$:$6$ (B--D, F--H); $3$ (E) & Coupling strength \\
$\varepsilon$ & $8$ ($3$:$1$:$15$ in Figs.~5, 4) & $0$:$1$:$15$; $8$ (E) & Bias parameter \\
$N_{\text{total}}$ & $L^2$ (Fig.~2); $2000$ (Fig.~4) & $2000$ & Total neurons generated \\
$N$ & $1024$ & $1024$ & Neurons sampled for analysis \\
$\Delta t_{\text{bin}}$ & $dt$ & $0.5$ & Spike count bin size \\
$T$ & $600$ & $300$ & Total simulation time \\
$K$ & $\{2,4,\ldots,256\}$ ($\{2,\ldots,128\}$ for the sweep in Figs.~5, 4) & $\{2,4,\ldots,128\}$ & Cluster sizes used in pRG \\
\bottomrule
\end{tabular}
\tocitem{Supplementary Table 4: Simulation parameters of the dynamic latent variable model}
\end{table}

\clearpage  
\begin{figure}[!t]
\centering
\includegraphics[width=0.9\linewidth]{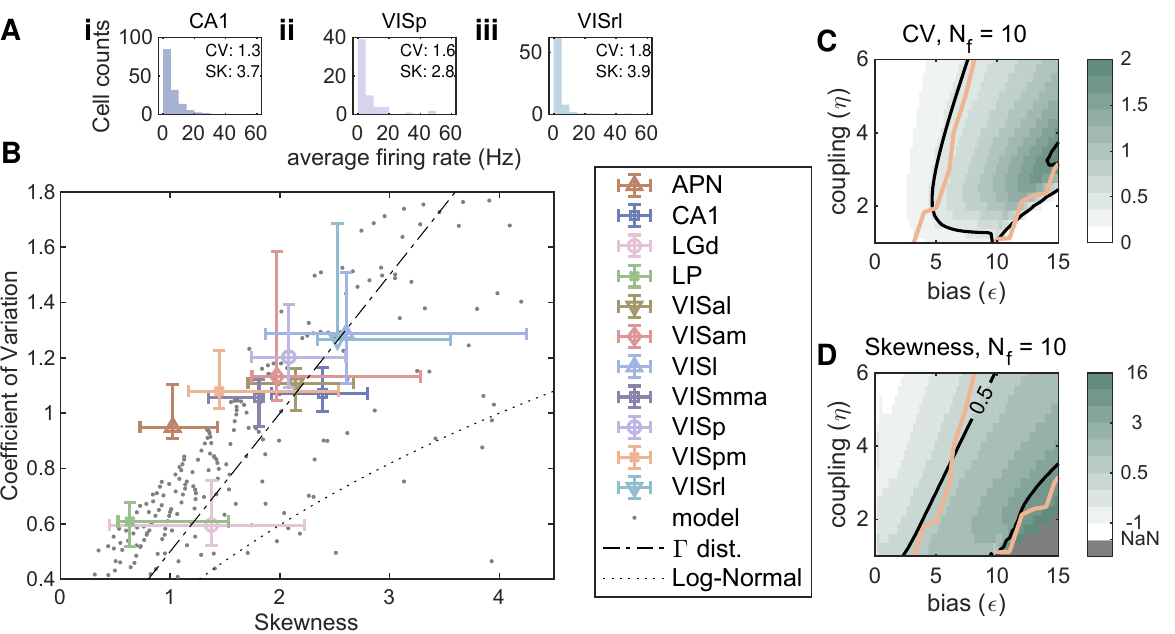}
\caption{\textbf{Firing rate variability and skewness in recordings and in the latent variable model.}
(\textit{A})~Distributions of average firing rates in three brain areas (i, CA1; ii, VISp; iii, VISrl), with their coefficient of variation (CV) and skewness (SK). Data from the Allen Brain Observatory Visual Coding dataset~\cite{siegleSurveySpikingMouse2021}.
(\textit{B})~CV versus skewness in the 11 brain areas with at least three recordings (mean and interquartile range over recordings). Grey dots, the LV model at individual parameter values. Lines, the CV--skewness relationships of $\Gamma$ (dash-dotted) and log-normal (dotted) distributions. In all areas of Supplementary Table~\ref{tab:cv_areas} but one (MGv, a single recording), skewness was closer to the value expected for a gamma distribution with the same CV ($2\,\mathrm{CV}$) than to that expected for a log-normal distribution ($\mathrm{CV}^3 + 3\,\mathrm{CV}$).
(\textit{C, D})~CV (\textit{C}) and skewness (\textit{D}) of the LV model ($N_f = 10$) across bias $\varepsilon$ and coupling $\eta$. Black contours, the range observed in the data (CV $0.4$--$1.8$, skewness $0.5$--$4.5$); orange contours, $p = 0.1$ for the power-law test of the eigenvalue spectrum (Fig.~3D of the main text).}
\label{fig:skewness_supp}
\tocitem{Supplementary Fig. 1: Firing rate variability and skewness}
\end{figure}

\begin{figure}[!t]
\centering
\includegraphics[width=0.9\linewidth]{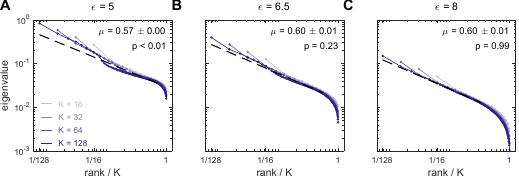}
\caption{\textbf{Eigenvalue spectra of fixed $\eta$}
(\textit{A-C})~Eigenvalue spectra of fixed $N_f = 10, \eta = 3$, and $\epsilon = 5,  6.5, 8$.}
\label{fig:spectra}
\tocitem{Supplementary Fig. 2: Eigenvalue Spectra}
\end{figure}


\end{document}